\newif\ifcameraready
\camerareadytrue
\newif\ifinternalcopy
\internalcopyfalse  % true = ORNL internal copy; false = OpenReview submission

\documentclass[10pt,twocolumn,letterpaper]{article}

\ifcameraready
  \usepackage{wacv}                       % CAMERA-READY version
\else
  \usepackage[review,applications]{wacv}  % REVIEW version, Applications track
\fi

\usepackage{graphicx}
\usepackage{booktabs}
\usepackage{amsmath,amssymb}
\usepackage{xspace}
\usepackage{xcolor}
\usepackage{url}
\usepackage{microtype}

\newcommand{\ds}{DOTCam-Wx\xspace}                 % dataset (redefined in main.tex to the same value)
\newcommand{\unc}{\texttt{uncertain}\xspace}        % the explicit uncertain option
\newcommand{\qweni}{Qwen3-VL-235B-Instruct\xspace}  % open-weight model
\newcommand{\gem}{Gemini~3.8~Flash\xspace}
\newcommand{\cla}{Claude~Sonnet~5\xspace}

\newcommand{\best}[1]{\textbf{#1}}                  % best model per column

\providecommand{\etal}{\emph{et al.}\xspace}

\makeatletter
\renewcommand\paragraph{\@startsection{paragraph}{4}{\z@}%
  {1.2ex \@plus .4ex \@minus .2ex}{-1em}{\normalfont\normalsize\bfseries}}
\makeatother
\definecolor{wacvblue}{rgb}{0.21,0.49,0.74}
\usepackage[pagebackref,breaklinks,colorlinks,allcolors=wacvblue]{hyperref}
\makeatletter
\renewcommand\paragraph{\@startsection{paragraph}{4}{\z@}%
  {3pt \@plus 2pt \@minus 1pt}{-1em}{\normalfont\normalsize\bfseries}}
\makeatother
\def\wacvPaperID{27} % <- replace ***** with the OpenReview submission number
\def\confName{WACV}
\def\confYear{2027}

\renewcommand{\ds}{DOTCam-Wx\xspace}

\title{Can Vision-Language Models Read Weather from Public Traffic Cameras? A Repeated Evaluation on Traffic Feeds}

\author{
Babita Babita$^{1}$ \qquad
Abhilasha J. Saroj$^{2}$ \qquad
Charles Cao$^{1}$\\
$^{1}$Department of Electrical Engineering and Computer Science\\
University of Tennessee, Knoxville, TN, USA\\
$^{2}$Oak Ridge National Laboratory, Oak Ridge, TN, USA\\
{\tt\small bbabita@vols.utk.edu, sarojaj@ornl.gov, cao@utk.edu}
\ifboolexpr{bool {cameraready} or bool {internalcopy}}{%
\thanks{This manuscript has been authored by UT-Battelle, LLC, under contract
DE-AC05-00OR22725 with the US Department of Energy (DOE). The US government
retains and the publisher, by accepting the article for publication, acknowledges that
the US government retains a nonexclusive, paid-up, irrevocable, worldwide license to
publish or reproduce the published form of this manuscript, or allow others to do so,
for US government purposes. DOE will provide public access to these results of
federally sponsored research in accordance with the DOE Public Access Plan
(\url{https://www.energy.gov/doe-public-access-plan}).}
}{}
}
\begin{document}
\raggedbottom      % no stretched gaps inside a column; spare space goes to the column bottom

\ifinternalcopy\toggletrue{wacvfinal}\fi
\maketitle

\ifinternalcopy\togglefalse{wacvfinal}\fi

%% =================================================================
\begin{abstract}
State Departments of Transportation (DOTs) publish live video from thousands of roadside
cameras, yet these feeds are rarely used to describe road conditions. Vision-language
models (VLMs) could do so without training a model for each camera, but it is unclear how
well they work on such low-quality video. We present \ds (``Wx'' stands for weather), a
controlled evaluation on 67 clips (11.3\,h) recorded from seven public highway traffic
cameras at 320$\times$240 under clear, rain, thunderstorm, post-rain and night
conditions, and manually annotated for rain condition, lighting, road surface, visibility
and traffic density. Three VLMs, Qwen3-VL-235B-Instruct, Gemini~3.8~Flash and
Claude~Sonnet~5, received the same input: six frames per clip and one zero-shot prompt
that allows an ``uncertain'' answer. Each model was run five times on a development split
of 18 clips and a held-out test split of 49 clips, producing 1{,}005 usable responses.
All three models reach 98\% on lighting, but lighting is saturated rather than solved: 48
of 49 test clips are daytime, so 98\% is also the score of always answering ``day'', and
no held-out camera contributes a night clip. Claude~Sonnet~5 reaches 89\% on road
surface, against 51\% for always answering the most common label, while on visibility
every model falls about 20 points below the trivial score. Rain is harder to judge: no
model clearly exceeds the 65\% most-common-label baseline on three-class rain condition,
and Qwen3-VL-235B-Instruct detects rain with 91\% accuracy while finding 73\% of rainy
responses, against 28\% for Gemini~3.8~Flash. The models make different and consistent
types of errors, which helps an agency choose a model by the mistakes it can tolerate,
and the five runs agree closely, with test accuracy varying by at most one of 49 clips on
rain condition. For deployment, road surface is the one attribute these results support,
and reporting uncertain responses and error types alongside accuracy gives a clearer
basis for extending them to rain intensity.
\end{abstract}
%% =================================================================
\vspace{-8pt}
\section{Introduction}
\label{sec:intro}

Vision-language models (VLMs) are general-purpose tools that accept images or video
together with a text question and return a structured answer, without being trained
separately for each task~\cite{radford2021learning,liu2023visual,bai2025qwen3vl}. This
changes how road infrastructure can be monitored. Conventional systems depend on
dedicated sensors, such as weather stations and pavement sensors, which must be installed
and maintained at each site~\cite{fhwa1996rwis}. VLMs can instead use the cameras that
already exist, an idea earlier work explored with trained models for road surface
condition~\cite{carrillo2020design,sutter2026machine}. State departments of
transportation (DOTs) publish live video from thousands of roadside cameras, and these
feeds could be turned into a record of rain, road wetness, visibility and lighting at
each location without labeled training data for every camera.

Such condition labels also form a basic layer of urban state representation: updated
every few minutes, they can be consumed directly by digital twins, routing systems and
traffic simulation~\cite{ketzler2020digital}. The layer is useful only if each value
carries an honest indication of its reliability, since a digital twin that receives a
confident ``no rain'' from a camera observing a downpour is worse off than one that
receives ``unknown'', and VLMs are known to describe image content that is not
there~\cite{li2023evaluating}. Evaluating VLMs for this purpose therefore requires
measuring not only how often they are correct, but also how they fail, when they decline
to answer, and whether they give the same answer on repeated queries.

Existing evaluations leave these questions largely open, because public traffic-camera
feeds differ in three respects from the imagery on which VLMs and weather datasets are
usually tested. First, the video quality is poor: our streams are 320$\times$240 pixels
at approximately 180\,kbps, more than an order of magnitude fewer pixels than roadside
question-answering benchmarks~\cite{zhou2025tumtraf,guan2025roadscenevqa}. Second, the
viewpoint is fixed, elevated and distant, whereas most adverse-weather datasets are
collected from a
vehicle~\cite{sakaridis2021acdc,yu2020bdd100k,bijelic2020seeing,yan2026obsdrivebench,awad2026benchmarking}.
Third, an agency must make a deployment decision rather than read a leaderboard, so it
needs to know whether a ``heavy rain'' prediction can be trusted, what type of error a
model makes when wrong, how often it declines to answer, and whether its output can be
parsed automatically.

To address these gaps, we propose a controlled evaluation of off-the-shelf VLMs on real
public traffic-camera feeds, in which the model is the only variable. To support it, we
curated \ds, an evaluation set recorded directly from a state agency's public feeds and
labeled with five scene attributes. The results show where current VLMs are reliable,
where they are not, and how stable their answers are across repeated runs. The
contributions of this paper are as follows.
\begin{enumerate}
\item \textbf{\ds}: 67 clips (11.3\,h) from seven public highway cameras, recorded at
the resolution and bitrate broadcast by the agency, with manual labels for five
attributes, a camera-grouped development/test split, and a recording procedure that lets
a comparable evaluation set be built from any public traffic-camera feed
(\cref{sec:data}).
\item \textbf{An evaluation setup in which the model is the only variable}: identical
hashed frames, one zero-shot prompt with an explicit \unc option under a stated decision
rule, five identical runs per model and split, and scoring that reports every accuracy
alongside two majority-class baselines, macro-F1, uncertain responses and format
compliance (\cref{sec:protocol}).
\item \textbf{Empirical findings} (\cref{sec:results}). Three VLMs from three providers
recognise road surface on held-out cameras well above the majority baseline (up to 89\%
against 51\%). Lighting accuracy equals the trivial score on a test split that is 48 of
49 daytime, visibility falls about 20 points below it, and three-class rain accuracy
stays within seven points of the baseline. Two models downgrade heavy rain to rain while
one denies it, and the downgrading models score 8 to 16 points higher on rain detection
in every one of five identical runs, whose run-to-run variation is one to two clips.
\item \textbf{Two lessons for fixed-camera evaluation.} Four of our six multi-clip
cameras were repointed between recording sessions, and a reference labelled over an
entire clip measures a different target from a model that observes six frames
(\cref{sec:data,sec:protocolgap}).
\end{enumerate}

%% =================================================================
\section{Related Work}
\label{sec:related}

\paragraph{Roadside VLM benchmarks.}
Vision-language evaluation on roadside cameras has expanded rapidly since 2025.
TUMTraf~VideoQA~\cite{zhou2025tumtraf} poses spatio-temporal questions about
infrastructure video, and RoadSceneVQA~\cite{guan2025roadscenevqa} addresses perception
and traffic-rule reasoning, including weather and lighting.
CrashSight~\cite{gan2026crashsight}, ACCIDENT~\cite{picek2026accident},
CCTVBench~\cite{zhou2026cctvbench} and the 10th AI City Challenge~\cite{tang2026the}
focus on crashes and anomalies. These benchmarks use curated, relatively high-quality
footage and address events rather than ambient conditions, while
TSBOW~\cite{huynh2026tsbow}, the closest fixed-camera weather benchmark, targets object
detectors rather than VLMs.

\paragraph{Public traffic-camera feeds.}
Few studies use the feeds that agencies publish. Zuo~\etal~\cite{zuo2025scaling}
combine a detector with a commercial VLM on New York City DOT cameras to count road
users, Sutter~\etal~\cite{sutter2026machine} classify road-surface condition at 45 NYSDOT
sites with a CNN, and Sadeghi~\etal~\cite{sadeghi2026vision} compare VLMs with a CNN for
roadside safety features. Yang~\etal~\cite{yang2025structured,yang2025multi} work with
public cameras from three states: one study distills a large VLM into a compact student
model for traffic interpretation~\cite{yang2025structured}, and the other uses a large
VLM to generate prompts that guide a smaller model on weather classification, pavement
wetness and congestion~\cite{yang2025multi}. Both build a pipeline around a chosen model.
We instead hold the frames and the prompt fixed and vary only the model, and we measure
what a single-model study cannot: which kind of error each model makes, how often it
declines to answer, whether its output parses, and how far its answers move across
identical runs. This yields findings that accuracy alone would not: an empty heavy-rain
column across 1{,}005 responses, and a split between models that downgrade heavy rain and
one that denies it, which decides how often rain is detected at all. The second study
also reports rainy scenes labelled as clear and per-class pavement-wetness accuracy of
57-59\% for rainy wet classes and 95\% for dry roads~\cite{yang2025multi}; with one
model and no intensity label it cannot show whether such errors depend on the model, and
with seven wetness classes against the two in our test split its accuracies are not
directly comparable to ours.

\paragraph{Adverse weather and VLM robustness.}
ACDC~\cite{sakaridis2021acdc}, BDD100K~\cite{yu2020bdd100k}, DAWN~\cite{kenk2020dawn} and
Seeing Through Fog~\cite{bijelic2020seeing} are collected from a vehicle and provide
categorical weather labels, while corruption
suites~\cite{hendrycks2019benchmarking,saxena2026vlmrobustbench} grade severity
synthetically. VLM-RobustBench~\cite{saxena2026vlmrobustbench} and
DIQ-H~\cite{wan2025value} report that VLM performance does not degrade monotonically with
perceived severity. ObsDriveBench~\cite{yan2026obsdrivebench} and
AWDB~\cite{awad2026benchmarking} evaluate VLMs under real adverse weather from the
driver's viewpoint, AWDB detecting winter weather almost perfectly from dashcam clips,
and Chen~\etal~\cite{chen2024driving} and Fourati~\etal~\cite{fourati2024novel} integrate
a language model into the vehicle. We study the infrastructure side, where the camera is
distant, fixed and low-bitrate.

\paragraph{Uncertain responses.}
MM-AQA~\cite{madhusudhan2026knowing} shows that multimodal models rarely return an
uncertain response even when the image cannot support an answer, and
Ferdous~\cite{ferdous2026small} finds that small VLMs report the same confidence on
degraded as on clear images. Following this work, every attribute in our setup permits an
explicit \unc response, reported separately from errors.

%% =================================================================
\section{The \ds Dataset}
\label{sec:data}

\begin{figure}[t]
\centering
\includegraphics[width=\columnwidth]{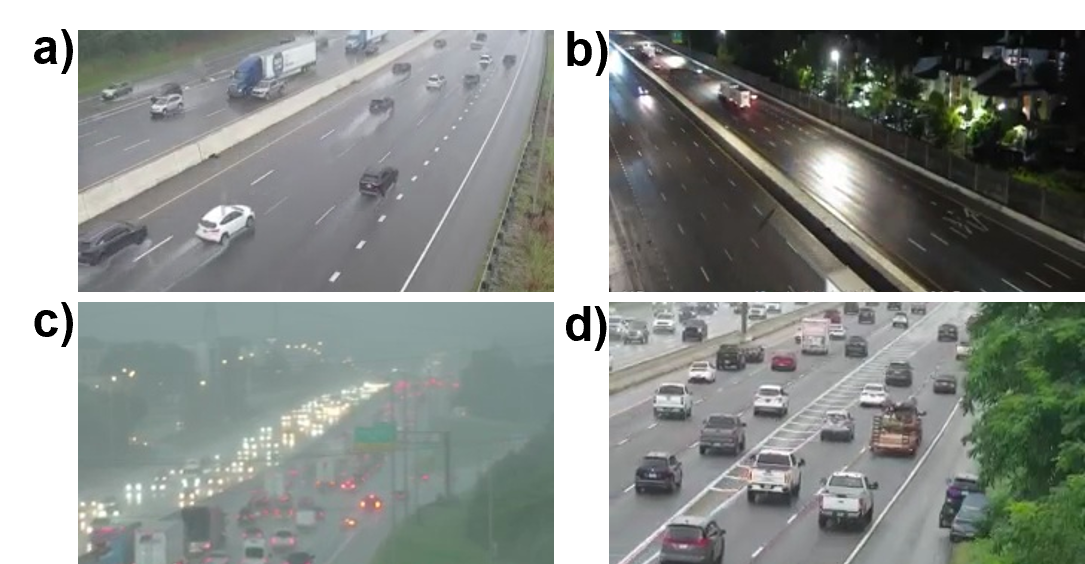}
\caption{Example frames from \ds: (a) rain, (b) night, (c) rain with dense traffic, (d) dense traffic on a dry road.}
\label{fig:examples-frames}
\end{figure}

\paragraph{Data collection.}
We collected video from SmartWay, the public traffic-information website of the Tennessee
Department of Transportation (TDOT),\footnote{\url{https://smartway.tn.gov/}} which
publishes live video from its roadside cameras as HTTP Live Streaming (HLS) feeds. Each
feed was recorded from its playlist with FFmpeg~\cite{ffmpeg} using stream copy, so the
stored video is identical to the broadcast, with a known frame rate and no browser
overlays, and saved as ten-minute MP4 segments with the start time in the filename. The
streams are H.264 at 320$\times$240, 15\,fps and approximately 180\,kbps, a native
quality we deliberately kept because it is what the agency operates: distant lanes span
only a few pixels, fine rain streaks are largely removed by compression, and wet asphalt
and headlight bloom dominate the night frames. Capture runs unattended across many
cameras and can be scheduled from a public weather forecast, which determines only when
to record and plays no part in labeling. We recorded seven highway cameras (C1-C7) on
one interstate corridor in one metropolitan area during August 2026, a month with
frequent thunderstorms. \ds contains 67 clips of 10 to 20 minutes (680 minutes, 11.3\,h)
covering clear, rain, thunderstorm, post-rain and night conditions
(\cref{fig:examples-frames}); six frames sampled from each clip give 402 frames.

\paragraph{Scene attributes and labels.}
Each clip carries one manual label for each of five scene attributes: rain condition,
lighting, road surface, visibility and traffic density. Every attribute has three
categories (\cref{tab:tasks}) and also admits an \unc label. Rain condition refers to
\emph{visible} rainfall rather than a measured rain rate, and traffic density is a
qualitative judgment of the visible travel lanes rather than a calibrated flow
measurement. A single annotator labeled the dominant condition over the full clip,
independently of the models, and labels are never shown to a model. We do not use
external meteorological data, because a single weather station cannot characterize
cameras several kilometers apart during a convective storm, and a method for public
traffic cameras must also work where no station is nearby. Gridded radar reanalysis, such
as NOAA MRMS, does not share this limitation and would provide an objective reference for
rain intensity, which we did not build here.

\begin{table}[t]
\centering
\small
\caption{Scene attributes and label categories.}
\label{tab:tasks}
\setlength{\tabcolsep}{6pt}
\begin{tabular}{@{}ll@{}}
\toprule
Attribute & Categories \\
\midrule
Rain condition (primary) & no visible rain / rain / heavy rain \\
Lighting & day / night / dawn-dusk \\
Road surface & dry / wet / standing water \\
Visibility & good / moderate / poor \\
Traffic density & low / medium / high \\
\bottomrule
\end{tabular}
\end{table}

\paragraph{Camera repointing.}
A fixed camera does not always observe a fixed scene. Fixed-camera methods commonly
assume that the view of a camera remains constant, so we tested this assumption. We
computed a median background for each clip, which removes vehicles, and correlated it
with the backgrounds of all other clips from the same camera (\cref{tab:fixity}). Only
two of the six multi-clip cameras maintained a single view. For the remaining four, some
pairs of clips correlate near zero because they show different stretches of road at
different zoom levels. Single-link clustering at a correlation threshold of 0.85 resolves
the 67 clips into \textbf{16 distinct views}. In public camera networks, the appropriate
unit of analysis is therefore the \emph{view}, verified from the pixels, and not the
camera identifier. The condition labels in this paper describe each clip independently
and do not depend on a constant scene.

\begin{table}[t]
\centering
\small
\caption{Median pairwise correlation of clip backgrounds per camera. Four of the six
multi-clip cameras were repointed.}
\label{tab:fixity}
\setlength{\tabcolsep}{5pt}
\begin{tabular}{@{}lccc@{}}
\toprule
Camera & Clips & Median corr. & Single view? \\
\midrule
C5 & 12 & 0.944 & yes \\
C3 & 12 & 0.935 & yes \\
C4 & 12 & 0.585 & no \\
C1 & 6  & 0.406 & no \\
C2 & 12 & 0.357 & no \\
C6 & 12 & 0.272 & no \\
\bottomrule
\end{tabular}
\end{table}

\paragraph{Data split.}
We hold out 49 clips from cameras C3-C7 for testing and develop the method on 18 clips
from cameras C1 (6 clips) and C2 (12 clips). The split is grouped by camera so that no
camera contributes to both sides. Consecutive clips from one camera may record the same
storm, and the effective sample size is therefore closer to the number of camera sessions than to the number of clips.
The 1{,}005 responses are likewise five repeated observations of 67 clips, not
1{,}005 independent scenes. The development split is small and unbalanced and is used
to expose failure modes rather than to rank models.

%% =================================================================
\section{Evaluation Setup}
\label{sec:protocol}

\begin{figure*}[t]
\centering
\includegraphics[width=\textwidth]{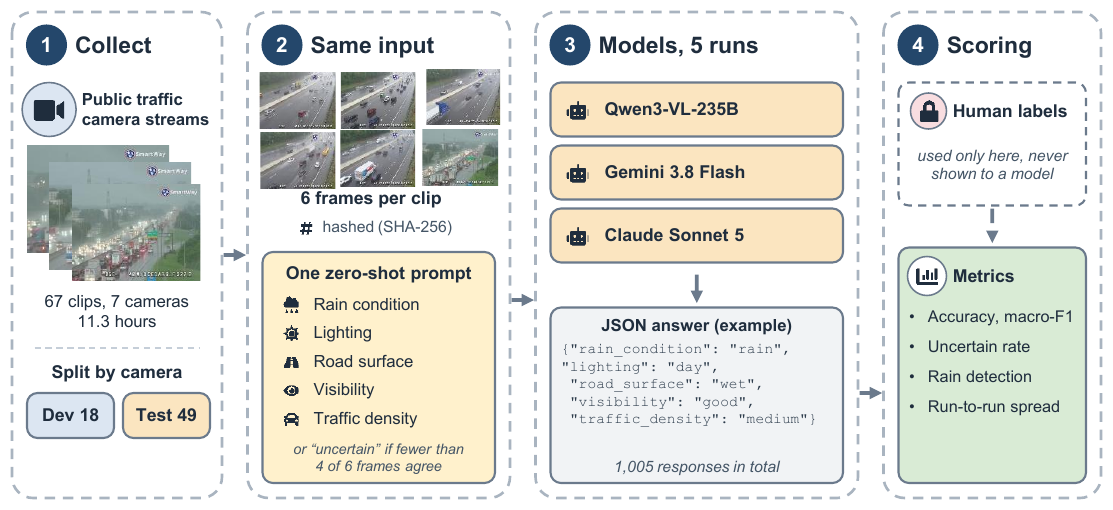}
\caption{Overview of the evaluation setup. Clips are recorded from the public stream and
split by camera, frames are hashed so that later runs cannot silently use different
images, each model is run five times on identical inputs, and human labels are used only
at scoring time.}
\label{fig:protocol}
\end{figure*}

\Cref{fig:protocol} summarizes the pipeline, which is designed so that any difference
in scores can be attributed to the model alone.

\paragraph{Frame sampling.}
From each clip we decode six frames at 10, 25, 40, 55, 70 and 85\% of its duration at
native resolution. Each frame is stored once and identified by its SHA-256 hash, and
every model receives the same six images in chronological order. Sparse image sampling
keeps models with different video interfaces comparable and bounds the cost.

\paragraph{Prompt and decision rule.}
The model answers all five attributes in a single JSON object. The prompt lists the
categories of \cref{tab:tasks} with their definitions and the decision rule: a
determinate label must be supported by at least four of the six frames, otherwise the
model must answer \unc, which makes an uncertain response a defined behaviour rather than
a parsing failure. The prompt is zero-shot with no worked examples, does not ask the
model to explain or reason step by step, and forbids any confidence score, explanation or
additional key.

\paragraph{Models.}
We evaluate three VLMs from three providers through a single API aggregator:
\qweni~\cite{bai2025qwen3vl} (open weights), \gem and \cla (proprietary).\footnote{\sloppy
Endpoints \nolinkurl{qwen/qwen3-vl-235b-a22b-instruct}, \nolinkurl{google/gemini-3.8-flash}
and \nolinkurl{anthropic/claude-sonnet-5}, October 2026. The serving provider and a
timestamp are logged with every response. Two pilot endpoints, one later withdrawn by its
provider, were used to develop the setup and are not reported here.} No model is
fine-tuned, since the question of interest is off-the-shelf deployment. All requests use
the same prompt and frames, a 4{,}096-token output cap and a 180\,s timeout. We did not
change the temperature or reasoning settings of any model, so each used its provider's
default. In our logs, \gem writes about 1{,}000 tokens of internal reasoning before each
answer and so uses more computation, while \qweni and \cla return only the labels; the
traces are saved but not used in scoring.

\paragraph{Repeated runs.}
Each model is run five times on each split with the same frames, prompt, labels, settings
and provider. One run gives 54 responses on development (18 clips, 3 models) and 147 on
test (49 clips, 3 models), so the five runs give 1{,}005 in total. Scores are the mean of
the five runs; the run-to-run range shows how much the answers change and is not a
confidence interval for the true accuracy. Confusion and error counts are summed over the
five runs, so a count out of 50 means 10 clips seen five times, and Wilson intervals,
where given, use a single run because five runs on the same clips are not independent
samples.

\paragraph{Scoring.}
Predictions are matched to the human labels only after all responses have been saved.
\emph{Accuracy} is the fraction of clips whose prediction matches the human label, with
\unc counted as incorrect. \emph{Macro-F1} averages F1 equally over the three fixed
categories of each attribute, with F1$=$0 for a category never predicted or never
present. Because the reference is unbalanced, every model is reported against two trivial
predictors. The \emph{dev-transferred} majority always answers the most frequent
development category and never sees a test label, so it needs no supervision. The
\emph{within-split} majority always answers the most frequent category of the split being
scored; it requires the labels and is thus an upper bound on any constant predictor, not
a method. The two coincide on development by construction and differ sharply on test
lighting, visibility and traffic density, so every comparison names which one it uses.
Rain condition is ordinal, so we also score \emph{rain detection} (rain or heavy rain
versus no visible rain) and count \emph{two-level errors} (heavy rain answered as no rain
or the reverse). Because \unc is permitted, we report \emph{coverage}, the fraction of
responses with a determinate answer, and \emph{selective accuracy}, the accuracy among
them. \emph{Reliability} covers whether a response was usable, whether it parsed as
strict JSON without cleanup, and how often each attribute was answered \unc.

\paragraph{Reproducibility.}
We retain every raw response, the frame hashes, the prompt, and the versions of the
label workbook and evaluation script. The prompt, frame sampling and request settings
were frozen before the first test run and used unchanged for all five runs.

%% =================================================================
\section{Results}
\label{sec:results}

\subsection{Development split}

\begin{table}[t]
\centering
\small
\caption{Accuracy (\%) on the development ($n{=}18$) and held-out test ($n{=}49$) splits,
mean over five runs. Majority predictors are defined in \cref{sec:protocol}. Bold: best
per column within a split.}
\label{tab:results}
\setlength{\tabcolsep}{3.5pt}
\begin{tabular}{@{}lccccc@{}}
\toprule
 & Rain & Light. & Road & Vis. & Traffic \\
\midrule
\multicolumn{6}{@{}l}{\emph{Development split}} \\
Majority (both coincide)  & 44.4 & 66.7 & 88.9 & 50.0 & 50.0 \\
\qweni & 28.9 & \textbf{94.4} & 88.9 & \textbf{52.2} & \textbf{67.8} \\
\gem   & \textbf{47.8} & 88.9 & 88.9 & 38.9 & 42.2 \\
\cla   & 28.9 & 88.9 & \textbf{94.4} & 51.1 & 41.1 \\
\midrule
\multicolumn{6}{@{}l}{\emph{Held-out test split}} \\
Majority, dev-transferred & 65.3 & 0.0  & 51.0 & 2.0  & 26.5 \\
Majority, within-split    & 65.3 & 98.0 & 51.0 & 98.0 & 51.0 \\
\qweni & \textbf{72.2} & \textbf{98.0} & 87.8 & 77.6 & \textbf{27.8} \\
\gem   & 67.8 & \textbf{98.0} & 79.6 & 78.8 & 24.5 \\
\cla   & 69.4 & \textbf{98.0} & \textbf{89.4} & \textbf{79.2} & 27.3 \\
\bottomrule
\end{tabular}
\end{table}

\begin{table}[t]
\centering
\small
\caption{Fixed-class macro-F1 (\%), with the same layout as \cref{tab:results}. Bold:
best per column within a split.}
\label{PUT-YOUR-TABLE-4-LABEL-HERE}
\setlength{\tabcolsep}{3.5pt}
\begin{tabular}{@{}lccccc@{}}
\toprule
 & Rain & Light. & Road & Vis. & Traffic \\
\midrule
\multicolumn{6}{@{}l}{\emph{Development split}} \\
Majority (both coincide)  & 20.5 & 26.7 & 31.4 & 22.2 & 22.2 \\
\qweni & 29.2 & \textbf{85.2} & 31.4 & 40.8 & \textbf{60.5} \\
\gem   & \textbf{37.5} & 60.0 & 31.4 & 30.4 & 42.9 \\
\cla   & 27.7 & 60.0 & \textbf{54.5} & \textbf{44.5} & 41.9 \\
\midrule
\multicolumn{6}{@{}l}{\emph{Held-out test split}} \\
Majority, dev-transferred & 26.3 & 0.0  & 22.5 & 1.3  & 14.0 \\
Majority, within-split    & 26.3 & 33.0 & 22.5 & 33.0 & 22.5 \\
\qweni & \textbf{42.8} & \textbf{33.0} & 58.5 & 34.2 & 16.3 \\
\gem   & 35.4 & \textbf{33.0} & 52.9 & \textbf{34.8} & 22.5 \\
\cla   & 38.6 & \textbf{33.0} & \textbf{59.6} & 29.5 & \textbf{27.5} \\
\bottomrule
\end{tabular}
\end{table}

\begin{table}[t]
\centering
\small
\caption{Correct answers over five runs against the clip-level label (left) and the
frame-level label (right), on clips with a determinate frame-level label.}
\label{tab:framegap}
\setlength{\tabcolsep}{4pt}
\begin{tabular}{@{}lccc@{}}
\toprule
& Rain (dev) & Rain (test) & Traffic (test) \\
\midrule
Clips (responses) & 7 (35) & 37 (185) & 42 (210) \\
\midrule
\qweni & 21 $\to$ 26 & 170 $\to$ 180 & 53 $\to$ 109 \\
\gem   & 29 $\to$ \best{32} & 166 $\to$ 181 & 54 $\to$ \best{177} \\
\cla   & 21 $\to$ 26 & 170 $\to$ \best{185} & 53 $\to$ 131 \\
\bottomrule
\end{tabular}
\end{table}

\paragraph{Rain condition.}
The development reference contains 8 clips with no visible rain, 3 with rain, and 7 with
heavy rain, so always answering ``no visible rain'' achieves 44.4\%. \gem averages
47.8\%, less than one clip above this baseline, while \qweni and \cla average 28.9\%,
nearly three clips below it. Macro-F1, which does not reward the majority category,
ranges from 28 to 38\%.

\paragraph{Road surface and lighting.}
Sixteen of the 18 roads are wet, so that always answering ``wet'' achieves 88.9\%. \qweni
and \gem do exactly this in every run, and their road macro-F1 (31.4\%) is identical to
the baseline. Only \cla distinguishes dry from wet surfaces, recognizing one of the two
dry roads and raising macro-F1 to 54.5\% of a possible 66.7\%. Lighting shows a
similar pattern. \gem and \cla label the 12 night and 4 day clips correctly and
assign ``day'' to both dawn-dusk clips (88.9\%), while \qweni recognises one of the two
dawn-dusk clips (94.4\%). If raw accuracy alone were reported, road surface and lighting
would appear nearly solved.

\paragraph{Visibility and traffic density.}
On the development split the two trivial
predictors coincide, and always answering ``moderate'' visibility or ``medium''
traffic achieves 50.0\%. In visibility, \gem (38.9\%) falls below this
development majority, and the other two models are within one clip of it. In
traffic density, \qweni averages 67.8\%, more than three clips above it, while
\gem and \cla fall below. As shown in \cref{sec:test}, this
advantage does not transfer to the test cameras. With only 18 clips, these differences are indicative rather than conclusive. Note also
that every night clip comes from camera C2, which contributes 12 of the 18 development
clips, so rain and darkness are confounded on this split.

\subsection{Rain condition analysis on the development split}

\begin{figure}[t]
\centering
\includegraphics[width=\linewidth]{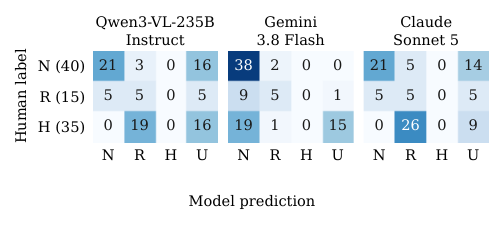}
\caption{Rain-condition confusion matrices on the development split, summed over five
runs (N: no visible rain, R: rain, H: heavy rain, U: \unc).}
\label{fig:confusion}
\end{figure}

\begin{table}[t]
\centering
\small
\caption{Rain condition under four scoring rules, summed over five runs.
\emph{Cov.}/\emph{Sel.}: determinate answers and accuracy among them. \emph{Rain
detection}: rain or heavy rain vs.\ no rain. \emph{2-lvl}: heavy rain answered ``no
rain'' or the reverse. $\leq$\emph{1}: within one level of the reference.}
\label{tab:scoring}
\setlength{\tabcolsep}{2.2pt}
\resizebox{\linewidth}{!}{%
\begin{tabular}{@{}lccccccc@{}}
\toprule
& 3-class & \multicolumn{2}{c}{Selective} & \multicolumn{2}{c}{Rain detection} & 2-lvl & $\leq$1 \\
\cmidrule(lr){3-4}\cmidrule(lr){5-6}
& acc.\ (\%) & cov. & sel.\ (\%) & acc.\ (\%) & recall & err. & \\
\midrule
\multicolumn{8}{@{}l}{\emph{Development} (10 rainy, 8 dry clips; 90 responses per model)} \\
\qweni & 28.9 & 53/90 & 49.1 & 50.0 & 24/50 & \best{0} & \best{53/53} \\
\gem   & \best{47.8} & 74/90 & \best{58.1} & 48.9 & 6/50 & 19 & 55/74 \\
\cla   & 28.9 & 62/90 & 41.9 & \best{57.8} & \best{31/50} & \best{0} & \best{62/62} \\
\midrule
\multicolumn{8}{@{}l}{\emph{Held-out test} (17 rainy, 32 dry clips; 245 responses per model)} \\
\qweni & \best{72.2} & 245/245 & \best{72.2} & \best{90.6} & \best{62/85} & \best{5} & \best{240/245} \\
\gem   & 67.8 & 237/245 & 70.0 & 75.1 & 24/85 & 24 & 213/237 \\
\cla   & 69.4 & 238/245 & 71.4 & 83.3 & 44/85 & 15 & 223/238 \\
\bottomrule
\end{tabular}}
\end{table}

\Cref{fig:confusion} shows the rain-condition confusion matrices summed over the five
runs, and \cref{tab:scoring} scores the same predictions by exact three-class label, rain
versus no rain, and two-level errors.

\paragraph{Heavy rain.}
Heavy-rain recall is 0/35 for every model: the ``heavy rain'' column is empty across all
270 development responses, so no model uses the top of the scale on these inputs.

\paragraph{Dependence on the scoring rule.}
\gem obtains the best three-class and selective accuracy, although 38 of its 43 correct
determinate answers are ``no visible rain''. Under rain detection, \cla, tied last on
three-class accuracy, ranks first: it detects rain in 31 of 50 rainy responses, or 6 to 7
of the 10 rainy clips in every run (Wilson 95\% interval for 6/10: 31 to 83\%), against 6
of 50 for \gem, or 0 to 2 clips per run. \cla and \qweni make no two-level error in any
run, whereas \gem makes 19, or 3 to 4 per run. A ranking by three-class accuracy would
therefore recommend the model that misses almost every rainy clip. Since the 18 clips
come from only two cameras, we treat this reversal as a reason to fix the scoring rule
before the test run, not as a conclusion about the models.

\subsection{Output reliability}

All 1{,}005 responses were usable after permitted cleanup, limited to removing a single
Markdown code fence around an otherwise valid JSON object. Any other surrounding text,
missing or extra keys, labels outside the allowed set, or an incomplete finish was
rejected, and each request was attempted at most three times. Strict JSON compliance
differs considerably: \qweni returned clean JSON in all 335 responses (90 development,
245 test), \cla in 299 (73 and 226, 89\%) and \gem in 225 (66 and 159, 67\%). For an
unattended pipeline spanning thousands of cameras, \gem's 33\% cleanup rate is an
engineering cost that accuracy tables do not capture. We did not use the JSON-enforcing
output modes some providers offer, which would likely narrow this gap, so these figures
reflect default API settings. Abstention also differs: on development, \qweni answered
\unc on rain condition in 37 of 90 responses, \cla in 28 and \gem in 16; on test, where
48 of 49 clips are daytime, \qweni never abstained, while \gem and \cla abstained on 8
and 7 of 245 responses.

\subsection{Held-out test split}
\label{sec:test}

\paragraph{Lighting and road surface.}
All three models label every day clip correctly in every run (98.0\%) and assign ``day''
to the single dawn-dusk clip. This is exactly the score of always answering ``day'' on a
split that is 48 of 49 daytime, and the fixed-class macro-F1 of 33.0\% is identical
across models, so lighting here measures the class balance rather than the models. Road
surface is balanced on test (25 wet, 24 dry), and here the models contribute the most
information: \cla averages 89.4\%, or 43 to 44 of 49 clips in every run (Wilson 95\%
interval for 44/49: 78 to 96\%), against 51.0\% for always answering ``wet'', and \qweni
(87.8\%) and \gem (79.6\%) also exceed the baseline by a wide margin.

\paragraph{Rain condition.}
Always answering ``no visible rain'' achieves 65.3\% on test. \qweni averages 72.2\% (35
or 36 of 49 clips), \cla 69.4\% (34 of 49 in every run) and \gem 67.8\%, margins of one
to four clips over the baseline. No test response predicts ``heavy rain'', so heavy-rain
recall is 0/50 for every model and the heavy-rain column is empty across all 1{,}005
responses in this study.

\paragraph{Error patterns on the test split.}
The difference between downgrading and denying models seen on the development split also
appears on the test cameras. Of the 50 responses to heavy-rain clips, \qweni answers
``rain'' on 45 and \cla on 34, whereas \gem answers ``no visible rain'' on 24 and
``rain'' on 18. All three models answer ``no visible rain'' on every one of the 160 dry
responses. This difference matters in practice (\cref{tab:scoring}). For rain detection,
\qweni reaches 90.6\% and finds rain in 62 of 85 rainy responses, or 12 to 13 of the 17
rainy clips in every run (interval for 12 of 17: 47 to 87\%). \cla reaches 83.3\% with
44 of 85, or 8 to 9 clips per run, and \gem reaches 75.1\% with 24 of 85, or 4 to 5 clips
per run (interval for 5 of 17: 13 to 53\%). Two-level errors, where heavy rain is called
no rain or the reverse, occur 5 times for \qweni, 15 times for \cla and 24 times for
\gem, out of 245 responses each. On the test split, \qweni ranks first and \gem last under
every rule in \cref{tab:scoring}. The ranking on the development split did not hold, but
the error patterns did. The two models that downgrade heavy rain are also the two that perform better on the
test cameras, although the splits differ in lighting as well as in camera (12 of 18
development clips are night, 48 of 49 test clips are day), so this is not due to camera change alone.

\paragraph{Visibility and traffic density.} Test visibility is almost uniformly good
(48 of 49 clips), so always answering ``good'' scores 98.0\%. Every model assigns
``moderate'' to 9 to 13 clips per run and therefore falls roughly 20 points below
that within-split predictor (77.6, 78.8 and 79.2\% for \qweni, \gem and \cla).
On this split the models are worse than a constant answer. Ten of these clips are also labelled heavy rain, and we did not re-examine their
visibility labels; if the models' ``moderate'' answers fall on these clips, part of
this shortfall reflects the reference rather than the models. Against the clip-level reference, traffic density sits
at the dev-transferred baseline and far below the within-split one: \qweni
averages 27.8\%, \cla 27.3\% and \gem 24.5\%, against 26.5\% for always answering
``medium'' and 51.0\% for always answering ``high''.
Of 125 responses to high-density clips, \qweni answers ``medium'' on 123, \cla on 104
and \gem on 89 (and ``low'' on 36). \qweni answers ``medium'' on 242 of its 245 test
responses, so its development advantage on this attribute arose from a split in which
``medium'' was more often the correct answer. As discussed in \cref{sec:protocolgap},
much of the remaining gap can be attributed to the reference.

\subsection{Repeatability across five runs}
\label{sec:repeat}

\begin{figure}[t]
\centering
\includegraphics[width=\linewidth]{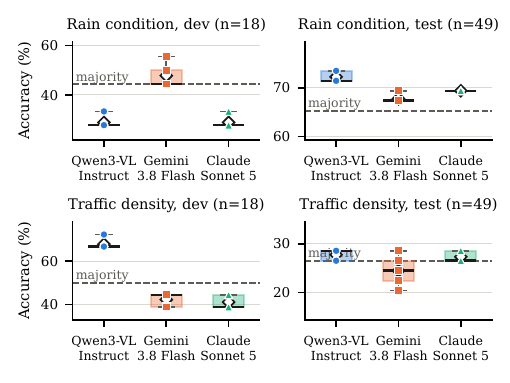}
\caption{Accuracy over five runs (box: quartiles; whiskers: range; line: median;
diamond: mean; dots: runs). Dashed: dev-transferred majority; within-split for test
traffic (51.0\%) is off-scale.}
\label{fig:repeat}
\end{figure}

\paragraph{Run-to-run variation.}
\Cref{fig:repeat} shows how much the rain-condition and traffic-density scores varied
between the five identical runs. On the development split, 13 of the 15 model-attribute
pairs varied by at most one clip, and none by more than two. On the test split, the
largest spread is 4 clips, for \gem on traffic density (20.4 to 28.6\%), and most spreads
are 0 to 2 clips. The widest macro-F1 spread, 24.2 to 52.1\% for \gem on development rain
condition, comes from one or two changed answers on the three rain clips. Because the
five runs share the same clips, frames and prompt, this spread measures decoding
variability under fixed inputs; a score that is identical across runs is not evidence
that it would be stable on a different storm.

\paragraph{Implications for model comparison.}
On test rain condition, the three models span 67.8 to 72.2\%, about two clips, and each
model's own spread is one clip, so these three-class scores should not be interpreted as
a ranking. Under rain detection, however, the gaps are 8 and 16 points, several times
larger than any run-to-run spread, and the order \qweni, \cla, \gem is the same in every
run; on road surface, \cla and \qweni exceed \gem by at least 6 points in every run. The
qualitative findings, namely that no model predicts heavy rain and that the downgrading
models detect rain more often than the denying one, hold in each individual run, and
strict JSON compliance varied by at most 4 of 49 test responses between runs, so the
compliance gap is also stable.

\subsection{Sensitivity to the reference labels}
\label{sec:protocolgap}
\iffalse
\begin{table}[t]
\centering
\small
\caption{Correct answers on clips...}
\label{tab:framegap}

% Your existing table code

\end{table}
\fi
The human reference and the model prompt do not define the same task. The annotator
labelled the dominant condition over the entire ten-minute clip, whereas each model sees
six frames with roughly ninety seconds of unobserved video between them. For traffic
density the definitions differ explicitly: the annotation guide asked for the busiest
moment, the prompt for a label holding in at least four of the six frames. A clip whose
downpour falls between two sampled frames, or whose congestion is shorter than the
interval between them, is therefore scored as a model error although the model never saw
the evidence. \Cref{tab:framegap} shows that scoring against frame-level labels raises
traffic-density correct answers far more than rain-condition ones, so much of the
traffic shortfall reflects the reference rather than the models. These gains are an
upper bound: the frame-level labels were produced by the same annotator with the
clip-level labels and earlier model answers visible, so they are not independent, and a
blind re-annotation, ideally by a second annotator, would be needed to turn this
sensitivity check into a primary result.

%% =================================================================
\section{Discussion}
\label{sec:discussion}

\paragraph{Implications for agencies.}
On public feeds at 320$\times$240, the VLMs we tested
separate dry from wet road surfaces on held-out cameras, the one attribute for which
these data support a recommendation. Day versus night is not established: 48 of 49 test
clips are daytime, no held-out camera contributes a night clip, and the 98.0\% all three
models reach is the score of always answering ``day''. None can yet grade rain intensity,
the condition an operator most needs during a storm. On traffic density every model sits
at the dev-transferred baseline and some 24 points below the within-split one, although
\cref{sec:protocolgap} suggests that much of this gap reflects the mismatch between the
clip-level reference and the six frames a model sees. For rain, the choice among models
is governed by error type rather than by three-class accuracy, where the differences
amount to two clips and lie within the run-to-run spread. \qweni and \cla, which reported
heavy rain as rain, detected rain in 73\% and 52\% of rainy test responses, whereas \gem,
which reported it as no rain, detected 28\%; this gap, observed in every run, determines
whether a storm raises an alert at all. Cost and latency differ as well: in the five-run
study, at October 2026 prices, one call cost about \$0.00025 with \qweni, \$0.0038 with
\cla and \$0.0104 with \gem, or about \$0.07, \$1.10 and \$3.00 per camera per day when
polling every five minutes. Median latency was 3.3\,s, 1.6\,s and 12.3\,s, the last
because \gem also generates about 1{,}000 reasoning tokens per answer; all three are far
below the polling interval.

\paragraph{Implications for urban state representation.}
A condition layer for a digital twin requires honest uncertainty more than marginal
accuracy, and in our runs uncertain responses were a weak and uneven signal. All 16 of
\gem's uncertain rain answers on development fell on rainy clips, yet it still answered
``no rain'' on 28 of 50 rainy responses, and \qweni never abstained on the daytime test
split. A VLM used as an urban sensor should therefore be reported with coverage and
selective accuracy, and a confident ``no rain'' should be treated as weak evidence.

\paragraph{Limitations.}
\emph{Coverage.} All clips come from one corridor in one metropolitan area during one
month, with no snow or fog, and pixel-level clustering resolves the seven cameras into 16
distinct views. The test split is almost entirely daytime with good visibility (48 of 49
clips each), so our lighting and
visibility results characterise this split rather than the attributes, and no conditional
analysis by lighting or visibility is possible. The study therefore supports an
exploratory finding about error patterns, not a reliability claim about deployment, which
would require independent corridors, multiple seasons and held-out night cameras.

\paragraph{Reference and setup.} Labels come from one annotator with no agreement measure
(\cref{sec:data}), so some disagreements may reflect category boundaries rather than
model errors. We used one prompt, one six-frame input and default provider settings
(\cref{sec:protocol}), so an error cannot be attributed to the model, prompt wording,
category definitions, sparse sampling or image quality.
The empty heavy-rain column, for example, may come from the six stills; native video or
a clear-weather reference frame from the same camera would test this. A cheaper
baseline, such as a wetness CNN or CLIP zero-shot, would show whether a large VLM is
needed.
%% =================================================================
\section{Conclusion}
\label{sec:conclusion}

We evaluated three vision-language models on public traffic-camera video at native
broadcast quality, with frames and prompt held fixed and every model run five times. The
models distinguished wet from dry road surfaces on held-out cameras, but none clearly
exceeded the majority baseline on three-class rain condition, none predicted heavy rain
in 1{,}005 responses, and lighting accuracy matched the trivial score on an almost
entirely daytime test split; traffic-density scores were shaped largely by the mismatch
between the clip-level reference and the six frames a model sees. In every run the
models failed differently: two downgraded heavy rain to rain, while the third more often
reported no rain. These exploratory findings come from one corridor, one annotator and
one prompt; within those limits, a VLM condition layer for urban state representation
seems better judged by its errors, uncertain responses and stability than by a single
accuracy figure. We
are not authorised to redistribute the video, so no frames, clips or labels are released;
\cref{sec:data} describes how a comparable evaluation set can be recorded from other
public traffic feeds.

\section{Acknowledgments}
This work is supported by the U.S. Department of Energy, Office of Critical Minerals and Energy Innovation (CMEI), specifically the Transportation Technologies Office under Contract No. DE-AC05-00OR22725; the National Science Foundation under Grants 2613350 and 2520347; and USDA-NIFA under Grant 2023-67021-40613.
\section{Legal Disclaimer}
The views expressed herein do not necessarily represent the views of the U.S. Department of Energy or the United States Government.

{
    \small
       \bibliographystyle{ieeetr}
    \bibliography{ref}

@inproceedings{awad2026benchmarking,
  author    = {Ali Awad and Tagore Rao Kosireddy and Krishna Mokkapati and Nibendra Bajracharya and Ashraf Saleem and Vinh Nguyen and Evan Lucas},
  title     = {Benchmarking Vision-Language Models for Traffic Scene Understanding in Inclement Winter Weather: The {AWDB} Benchmark},
  booktitle = {Proceedings of the IEEE/CVF Winter Conference on Applications of Computer Vision Workshops (WACVW)},
  pages     = {1747--1760},
  year      = {2026}
}

@article{bai2025qwen3vl,
  author  = {Shuai Bai and Yuxuan Cai and Ruizhe Chen and Keqin Chen and Xionghui Chen and Zesen Cheng and others},
  title   = {{Qwen3-VL} Technical Report},
  journal = {arXiv preprint arXiv:2511.21631},
  year    = {2025}
}

@inproceedings{bijelic2020seeing,
  author    = {Mario Bijelic and Tobias Gruber and Fahim Mannan and Florian Kraus and Werner Ritter and Klaus Dietmayer and Felix Heide},
  title     = {Seeing Through Fog Without Seeing Fog: Deep Multimodal Sensor Fusion in Unseen Adverse Weather},
  booktitle = {Proceedings of the IEEE/CVF Conference on Computer Vision and Pattern Recognition (CVPR)},
  pages     = {11682--11692},
  year      = {2020}
}

@inproceedings{chen2024driving,
  author    = {Long Chen and Oleg Sinavski and Jan H{\"u}nermann and Alice Karnsund and Andrew James Willmott and Danny Birch and Daniel Maund and Jamie Shotton},
  title     = {Driving with {LLMs}: Fusing Object-Level Vector Modality for Explainable Autonomous Driving},
  booktitle = {IEEE International Conference on Robotics and Automation (ICRA)},
  year      = {2024}
}

@article{ferdous2026small,
  author  = {M. M. Asif Ferdous},
  title   = {Small Vision-Language Models Know When They Are Wrong but Cannot Say So: A Two-Model Study of Stated Versus Internal Confidence Under Realistic Image Degradation},
  journal = {arXiv preprint arXiv:2607.22034},
  year    = {2026}
}

@misc{ffmpeg,
  author       = {{FFmpeg developers}},
  title        = {{FFmpeg}: A Complete, Cross-Platform Solution to Record, Convert and Stream Audio and Video},
  howpublished = {\url{https://ffmpeg.org}},
  year         = {2026},
  note         = {Accessed August 2026}
}

@article{fourati2024novel,
  author  = {Sonda Fourati and Wael Jaafar and Noura Baccar},
  title   = {A Novel {MLLM}-Based Approach for Autonomous Driving in Different Weather Conditions},
  journal = {arXiv preprint arXiv:2411.10603},
  year    = {2024}
}

@article{gan2026crashsight,
  author  = {Rui Gan and Junyi Ma and Pei Li and Xingyou Yang and Kai Chen and Sikai Chen and Bin Ran},
  title   = {{CrashSight}: A Phase-Aware, Infrastructure-Centric Video Benchmark for Traffic Crash Scene Understanding and Reasoning},
  journal = {arXiv preprint arXiv:2604.08457},
  year    = {2026}
}

@article{guan2025roadscenevqa,
  author  = {Runwei Guan and Rongsheng Hu and Shangshu Chen and Ningyuan Xiao and Xue Xia and Jiayang Liu and Beibei Chen and Ziren Tang and Ningwei Ouyang and Shaofeng Liang and Yuxuan Fan and Wanjie Sun and Yutao Yue},
  title   = {{RoadSceneVQA}: Benchmarking Visual Question Answering in Roadside Perception Systems for Intelligent Transportation System},
  journal = {arXiv preprint arXiv:2511.18286},
  year    = {2025}
}

@inproceedings{hendrycks2019benchmarking,
  author    = {Dan Hendrycks and Thomas Dietterich},
  title     = {Benchmarking Neural Network Robustness to Common Corruptions and Perturbations},
  booktitle = {International Conference on Learning Representations (ICLR)},
  year      = {2019}
}

@inproceedings{huynh2026tsbow,
  author    = {Ngoc Doan-Minh Huynh and Duong Nguyen-Ngoc Tran and Long Hoang Pham and Tai Huu-Phuong Tran and Hyung-Joon Jeon and Huy-Hung Nguyen and Duong Khac Vu and Hyung-Min Jeon and Son Hong Phan and Quoc Pham-Nam Ho and Chi Dai Tran and Trinh Le Ba Khanh and Jae Wook Jeon},
  title     = {{TSBOW}: Traffic Surveillance Benchmark for Occluded Vehicles Under Various Weather Conditions},
  booktitle = {Proceedings of the AAAI Conference on Artificial Intelligence},
  year      = {2026}
}

@article{kenk2020dawn,
  author  = {Mourad A. Kenk and M. Hassaballah},
  title   = {{DAWN}: Vehicle Detection in Adverse Weather Nature Dataset},
  journal = {arXiv preprint arXiv:2008.05402},
  year    = {2020}
}

@article{madhusudhan2026knowing,
  author  = {Nishanth Madhusudhan and Vikas Yadav and Alexandre Lacoste},
  title   = {Knowing When Not to Answer: Evaluating Abstention in Multimodal Reasoning Systems},
  journal = {arXiv preprint arXiv:2604.14799},
  year    = {2026}
}

@article{picek2026accident,
  author  = {Lukas Picek and Michal {\v{C}}erm{\'a}k and Marek Hanzl and Vojt{\v{e}}ch {\v{C}}erm{\'a}k},
  title   = {{ACCIDENT}: A Benchmark Dataset for Vehicle Accident Detection from Traffic Surveillance Videos},
  journal = {arXiv preprint arXiv:2604.09819},
  year    = {2026}
}

@article{sadeghi2026vision,
  author  = {Maede Sadeghi and Ali Mansouri and Abdolmajid Erfani},
  title   = {Vision-Language Models for Highway Roadside Safety Management: A Comparative Study},
  journal = {Journal of Management in Engineering},
  volume  = {42},
  number  = {1},
  year    = {2026}
}

@inproceedings{sakaridis2021acdc,
  author    = {Christos Sakaridis and Dengxin Dai and Luc Van Gool},
  title     = {{ACDC}: The Adverse Conditions Dataset with Correspondences for Semantic Driving Scene Understanding},
  booktitle = {Proceedings of the IEEE/CVF International Conference on Computer Vision (ICCV)},
  pages     = {10765--10775},
  year      = {2021}
}

@article{saxena2026vlmrobustbench,
  author  = {Rohit Saxena and Alessandro Suglia and Pasquale Minervini},
  title   = {{VLM-RobustBench}: A Comprehensive Benchmark for Robustness of Vision-Language Models},
  journal = {arXiv preprint arXiv:2603.06148},
  year    = {2026}
}

@article{sutter2026machine,
  author  = {Carly Sutter and Kara J. Sulia and Nick P. Bassill and Christopher D. Wirz and Christopher D. Thorncroft and Jay C. Rothenberger and Vanessa Przybylo and Mariana G. Cains and Jacob Radford and David Aaron Evans},
  title   = {Machine Learning Detection of Road Surface Conditions: A Generalizable Model Using Traffic Cameras and Weather Data},
  journal = {International Journal of Transportation Science and Technology},
  year    = {2026}
}

@article{tang2026the,
  author  = {Zheng Tang and Shuo Wang and David C. Anastasiu and Ming-Ching Chang and Anuj Sharma and others},
  title   = {The 10th {AI} City Challenge},
  journal = {arXiv preprint arXiv:2608.17044},
  year    = {2026}
}

@article{wan2025value,
  author  = {Hanwen Wan and Zexin Lin and Yixuan Deng and Xiaoqiang Ji},
  title   = {Value-Guided Iterative Refinement and the {DIQ-H} Benchmark for Evaluating {VLM} Robustness},
  journal = {arXiv preprint arXiv:2512.03992},
  year    = {2025}
}

@article{yan2026obsdrivebench,
  author  = {Qiao Yan and Yihan Wang and Zhenghao Xing and Jiaqi Xu and Pheng-Ann Heng},
  title   = {{ObsDriveBench}: Benchmarking Multimodal Understanding Under Adverse Weather with Observability Awareness},
  journal = {arXiv preprint arXiv:2607.23537},
  year    = {2026}
}

@article{yang2025multi,
  author  = {Yunxiang Yang and Ningning Xu and Jidong J. Yang},
  title   = {Multi-Agent Visual-Language Reasoning for Comprehensive Highway Scene Understanding},
  journal = {Applied Computing and Intelligence},
  volume  = {5},
  number  = {2},
  pages   = {315--336},
  year    = {2025}
}

@article{yang2025structured,
  author  = {Yunxiang Yang and Ningning Xu and Jidong J. Yang},
  title   = {Structured Prompting and Collaborative Multi-Agent Knowledge Distillation for Traffic Video Interpretation and Risk Inference},
  journal = {Computers},
  volume  = {14},
  number  = {11},
  pages   = {490},
  year    = {2025}
}

@inproceedings{yu2020bdd100k,
  author    = {Fisher Yu and Haofeng Chen and Xin Wang and Wenqi Xian and Yingying Chen and Fangchen Liu and Vashisht Madhavan and Trevor Darrell},
  title     = {{BDD100K}: A Diverse Driving Dataset for Heterogeneous Multitask Learning},
  booktitle = {Proceedings of the IEEE/CVF Conference on Computer Vision and Pattern Recognition (CVPR)},
  pages     = {2636--2645},
  year      = {2020}
}

@inproceedings{zhou2025tumtraf,
  author    = {Xingcheng Zhou and Konstantinos Larintzakis and Hao Guo and Walter Zimmer and Mingyu Liu and Hu Cao and Jiajie Zhang and Venkatnarayanan Lakshminarasimhan and Leah Strand and Alois Knoll},
  title     = {{TUMTraf VideoQA}: Dataset and Benchmark for Unified Spatio-Temporal Video Understanding in Traffic Scenes},
  booktitle = {Proceedings of the 42nd International Conference on Machine Learning (ICML)},
  pages     = {78786--78811},
  year      = {2025}
}

@article{zhou2026cctvbench,
  author  = {Xingcheng Zhou and Hao Guo and Rui Song and Walter Zimmer and Mingyu Liu and Andr{\'e} Schamschurko and Hu Cao and Alois Knoll},
  title   = {{CCTVBench}: Contrastive Consistency Traffic {VideoQA} Benchmark for Multimodal {LLMs}},
  journal = {arXiv preprint arXiv:2604.20460},
  year    = {2026}
}

@article{zuo2025scaling,
  author  = {Fan Zuo and Donglin Zhou and Jingqin Gao and Kaan Ozbay},
  title   = {Scaling Traffic Insights with {AI} and Language Model-Powered Camera Systems for Data-Driven Transportation Decision Making},
  journal = {arXiv preprint arXiv:2510.09981},
  year    = {2025}
}

@inproceedings{radford2021learning,
  author    = {Alec Radford and Jong Wook Kim and Chris Hallacy and Aditya Ramesh and Gabriel Goh and Sandhini Agarwal and Girish Sastry and Amanda Askell and Pamela Mishkin and Jack Clark and Gretchen Krueger and Ilya Sutskever},
  title     = {Learning Transferable Visual Models From Natural Language Supervision},
  booktitle = {Proceedings of the 38th International Conference on Machine Learning (ICML)},
  series    = {Proceedings of Machine Learning Research},
  volume    = {139},
  pages     = {8748--8763},
  year      = {2021}
}

@inproceedings{liu2023visual,
  author    = {Haotian Liu and Chunyuan Li and Qingyang Wu and Yong Jae Lee},
  title     = {Visual Instruction Tuning},
  booktitle = {Advances in Neural Information Processing Systems (NeurIPS)},
  volume    = {36},
  pages     = {34892--34916},
  year      = {2023}
}

@techreport{fhwa1996rwis,
  author      = {{Federal Highway Administration}},
  title       = {Better Weather and Pavement Information Mean Faster Storm Cleanup},
  institution = {U.S. Department of Transportation, Road Weather Management Program},
  number      = {FHWA-SA-96-045},
  year        = {1996}
}

@misc{carrillo2020design,
  author = {Juan Carrillo and Mark Crowley and Guangyuan Pan and Liping Fu},
  title  = {Design of Efficient Deep Learning Models for Determining Road Surface Condition from Roadside Camera Images and Weather Data},
  howpublished = {arXiv preprint arXiv:2009.10282},
  year   = {2020}
}

@article{ketzler2020digital,
  author  = {Bernd Ketzler and Vasilis Naserentin and Fabio Latino and Christoforos Zangelidis and Liane Thuvander and Anders Logg},
  title   = {Digital Twins for Cities: A State of the Art Review},
  journal = {Built Environment},
  volume  = {46},
  number  = {4},
  pages   = {547--573},
  year    = {2020},
  doi     = {10.2148/benv.46.4.547}
}

@inproceedings{li2023evaluating,
  author    = {Yifan Li and Yifan Du and Kun Zhou and Jinpeng Wang and Xin Zhao and Ji-Rong Wen},
  title     = {Evaluating Object Hallucination in Large Vision-Language Models},
  booktitle = {Proceedings of the 2023 Conference on Empirical Methods in Natural Language Processing (EMNLP)},
  pages     = {292--305},
  year      = {2023},
  doi       = {10.18653/v1/2023.emnlp-main.20}
}
}

\end{document}